\documentclass[11pt,a4paper]{article}
\usepackage[T1]{fontenc}
\usepackage{lmodern}
\usepackage[margin=1in]{geometry}
\usepackage{amsmath,amssymb,amsthm,mathtools}
\usepackage{microtype}
\usepackage{needspace}
\usepackage{xcolor}
\usepackage{graphicx}
\usepackage{tikz}
\usetikzlibrary{arrows.meta,positioning,calc,fit}
\usepackage[hidelinks]{hyperref}
\newtheorem{theorem}{Theorem}
\newtheorem{lemma}[theorem]{Lemma}
\newtheorem{claim}[theorem]{Claim}
\newtheorem{corollary}[theorem]{Corollary}
\newtheorem{proposition}[theorem]{Proposition}
\theoremstyle{remark}

\newcommand{\OPT}{\operatorname{OPT}}
\newcommand{\dist}{\operatorname{dist}}
\newcommand{\DST}{\mathsf{DST}}
\newcommand{\SC}{\mathsf{SantaClaus}}
\newcommand{\SCthree}{\mathsf{SantaClaus}_{\{0,1,\infty\}}}
\newcommand{\ArbLB}{\mathsf{Arb\text{-}LB}}
\newcommand{\ArbUB}{\mathsf{Arb\text{-}UB}}
\newcommand{\ArbUBlog}{\mathsf{Arb\text{-}UB}_{\log n}}
\newcommand{\DTM}{\mathsf{DTM}}
\newcommand{\spred}{\le_{\mathrm{subpoly}}}
\newcommand{\outdeg}{\deg^{+}}
\newcommand{\problemstatement}[3]{%
  \par\medskip\noindent
  \fbox{\begin{minipage}{\dimexpr\linewidth-2\fboxsep-2\fboxrule\relax}
    \textbf{#1}\par\smallskip
    \begin{list}{}{\setlength{\leftmargin}{4.2em}%
      \setlength{\labelwidth}{3.6em}\setlength{\labelsep}{.6em}%
      \setlength{\topsep}{0pt}\setlength{\itemsep}{4pt}%
      \setlength{\parsep}{0pt}}
      \item[\textbf{Input:}] #2
      \item[\textbf{Output:}] #3
    \end{list}
  \end{minipage}}\par\medskip}
\allowdisplaybreaks[1]
\hypersetup{
 pdftitle={Improving the State-of-the-Art for Directed Steiner Tree is not harder than for Santa Claus or Directed Telephone Multicast},
 pdfauthor={\'{E}tienne Bamas, Bundit Laekhanukit, Shi Li, Lars Rohwedder},
 pdfsubject={Subpolynomial-approximation-preserving reductions to allocation and degree-constrained arborescences},
 pdfkeywords={Directed Steiner Tree, Santa Claus, arborescence, degree bounds, approximation algorithms, height reduction}}
\title{Improving the State-of-the-Art for Directed Steiner Tree is not harder than for Santa Claus or Directed Telephone Multicast}
\author{
  \'{E}tienne Bamas \\ EPFL
  \and
  Bundit Laekhanukit \\ INSAIT
  \and
  Shi Li \\ Nanjing University
  \and
  Lars Rohwedder \\ University of Southern Denmark
}
\date{}

\begin{document}
\maketitle

\begin{abstract}
We connect several long-standing open problems in the area of approximation algorithms.

We show that a polynomial-time $n^{o(1)}$-approximation for the
Santa Claus problem implies a polynomial-time $n^{o(1)}$-approximation
for Directed Steiner Tree.
The implication already holds
for Santa Claus instances whose values belong to $\{0,1,\infty\}$.
An $n^{o(1)}$-approximation for the Directed Telephone Multicast problem also implies a $n^{o(1)}$-approximation
for Directed Steiner Tree. Thus, improving the state-of-the-art polynomial-time approximation for either Santa Claus or Directed Telephone Multicast would imply an improvement in the state-of-the-art for Directed Steiner Tree.

As an intermediate problem, we reduce to arborescence problems with
vertex-specific lower or upper bounds on out-degrees, which may be of independent interest.

While approximation-preserving reductions between the main problems above are not known, 
reductions that only preserve subpolynomial approximation rates are more flexible and give rise to some novel 
techniques.
\end{abstract}

\section{Introduction}\label{sec:intro}

Directed Steiner Tree, Directed Telephone Multicast, and the Santa Claus problem arise in network
design and fair allocation. Although the problems seem
very different, their approximation guarantees exhibit a similar gap
between polynomial and quasi-polynomial time. The algorithmic techniques used in these problems are also closely related.
For example, a framework by
Bamas, Li, and Rohwedder~\cite{DBLP:journals/corr/abs-2511-03490} captures those problems
and several others; we discuss these connections in more detail in
Section~\ref{sec:related}.

We begin by introducing Directed Steiner Tree and reviewing the
state-of-the-art approximation algorithms.

\problemstatement{Directed Steiner Tree (DST)}
{A directed graph $G=(V,E)$, a root $r\in V$, a terminal set
 $K\subseteq V\setminus\{r\}$, and edge costs $c_e\in\mathbb Q_{\ge0}$.}
{A subgraph $H\subseteq G$ that contains a directed path from the root
 to every terminal and minimizes $\sum_{e\in E(H)}c_e$.}

The classical algorithm of Charikar et al.~\cite{DBLP:journals/jal/CharikarCCDGGL99}
gives a polynomial-time $O(k^\varepsilon)$-approximation for every fixed
$\varepsilon>0$, where $k=|K|$ is the number of terminals. Better
(polylogarithmic) approximations are known only in quasi-polynomial
time~\cite{DBLP:conf/stoc/0001LL19}. It is a central open question of the
field whether the gap to the quasi-polynomial-time approximation rate
can be closed (or reduced).

In the \emph{Santa Claus problem},
indivisible items must be distributed among players with different
valuations. The objective measures the value received by the least
satisfied player.

\problemstatement{Santa Claus}
{A player set $P$, an item set $J$, and a value
 $v_{pj}\in\mathbb Q_{\ge0}$ for each player $p\in P$ and item $j\in J$.}
{An assignment $\sigma:J\to P$ of items to players, maximizing
 $\min_{p\in P}\sum_{j:\sigma(j)=p}v_{pj}$.}

Chakrabarty, Chuzhoy, and
Khanna~\cite{DBLP:conf/focs/ChakrabartyCK09} obtain an
$O(n^\varepsilon)$-approximation in polynomial time for every fixed
$\varepsilon>0$, and a polylogarithmic approximation in quasi-polynomial
time. Here, $n=|P|+|J|$. Many other problems have a similar state-of-the-art, among which the Directed Telephone Multicast (DTM) that we define below.

\problemstatement{Directed Telephone Multicast ($\DTM$)}
{A directed graph $G=(V,E)$, a root $r\in V$, and a terminal set
 $K\subseteq V\setminus\{r\}$. Initially, only $r$ knows a message.}
{A minimum-length schedule that informs every terminal, where in each
 round an informed vertex may call one out-neighbor and no vertex
 participates in more than one call.}

Recently, Kamali and Seyed-Javadi~\cite{kamali2026approximating} gave an
$O(k^\varepsilon)$-approximation in polynomial time for every fixed
$\varepsilon>0$, where $k=|K|$, and an $O(\log^4 k)$-approximation in
quasi-polynomial time. They also observed that the problem
can be reduced to a degree bounded variant of Directed Steiner Tree.

Along the way in this paper, we will consider two other network design
problems, which may be of independent interest and that we define here.
An \emph{out-tree} rooted at $r$ is a directed tree whose edges point
away from $r$. The tree may omit vertices
of the input graph. Write $\outdeg_F(v)$ for the number of children of
$v$ in an out-tree $F$. We consider the following problem.

\problemstatement{Arborescence with lower degree bounds ($\ArbLB$)}
{A directed graph $G=(V,E)$, a root $r\in V$, and an integer
 $d_v\ge0$ for each vertex $v\in V$.}
{An out-tree $F\subseteq G$ rooted at $r$ with
 $\outdeg_F(v)\ge d_v$ for every $v\in V(F)$.}

Complementary to the previous problem, we will also
consider the following degree upper bound variant.
Here a prescribed leaf set specifies which vertices the tree must reach.

\problemstatement{Arborescence with upper degree bounds ($\ArbUB$)}
{A directed graph $G=(V,E)$, a root $r\in V$, a leaf set
 $\emptyset\ne T\subseteq V\setminus\{r\}$, and an integer $d_v\ge0$ for each
 vertex $v\in V$.}
{An out-tree $F\subseteq G$ rooted at $r$ whose leaf set is exactly $T$
 and with $\outdeg_F(v)\le d_v$ for every $v\in V(F)$.}

Under the promise that an exact solution
exists, an $\alpha$-approximation returns an out-tree satisfying
$\outdeg_F(v)\ge d_v/\alpha$ for $\ArbLB$, or
$\outdeg_F(v)\le\alpha d_v$ for $\ArbUB$, at every included vertex.
The leaf set in $\ArbUB$ must remain exactly $T$.

For a fixed target $d$, the case $d_v\in\{0,d\}$ of $\ArbLB$ is the single-root
version of the max-min degree arborescence problem introduced by Bateni,
Charikar, and Guruswami~\cite{DBLP:conf/stoc/BateniCG09} and further
studied by Bamas and Rohwedder~\cite{DBLP:conf/stoc/BamasR23}. These works also
allow several roots. Similarly, $\ArbUB$ is a special case of degree-bounded
DST~\cite{DBLP:journals/algorithmica/GuoKLLVX22} with all edge costs zero. 

\subsection{Results}\label{sec:results}

We write $X\spred Y$ if a polynomial-time subpolynomial approximation for
$Y$ implies one for $X$. Let $\SCthree$ denote the restriction of $\SC$ to values in $\{0,1,\infty\}$. 
Furthermore, let $\ArbUB_{\log n}$ denote the problem variant on a layered graph with $O(\log n)$ layers.
The results in this paper can be summarized in the following diagram: 
\begin{equation*}
 \DST\spred 
 \begin{cases} \ArbLB\spred\SCthree\spred\SC \\
 \ArbUB_{\log n} \spred \begin{cases} \DTM \\ \ArbUB \end{cases} .\vspace{-0.75em}
 \end{cases}
\end{equation*}
The arguably most important reduction is from $\DST$ to $\SC$, which we state in more detail in the following theorem.
\begin{theorem}\label{thm:main}
A polynomial-time subpolynomial approximation for the Santa Claus problem
implies a polynomial-time subpolynomial approximation for Directed Steiner
Tree. It suffices to have such an algorithm for Santa Claus with values
in $\{0,1,\infty\}$.

More precisely, there is an absolute constant $C$ with the following
property. Let $\rho(N)\ge2$ be nondecreasing, where $N$ is the number
of players plus items. Suppose Santa Claus admits a polynomial-time
$\rho(N)$-approximation. For every integer
$1\le h\le\lceil\log_2 n\rceil$, there is a polynomial-time algorithm
for DST on $n$ vertices with approximation ratio
\begin{equation}\label{eq:main-general-rate}
 O\!\left(hn^{1/h}\log n
       [C\rho(n^C)\log n]^h\right).
\end{equation}
If the Santa Claus algorithm applies only to values in $\{0,1,\infty\}$,
then for every pair of integers $1\le h,t\le\lceil\log_2 n\rceil$
there is a polynomial-time algorithm for DST with approximation ratio
\begin{equation}\label{eq:main-global-rate}
 O\!\left(hn^{1/h}\log n
       [Cn^{C/t}\rho(n^C)^t\log n]^h\right).
\end{equation}
\end{theorem}
By choosing $h$ from a sufficiently slow growing function in $n$, one can derive the subpolynomial implication.
We derive similar tradeoffs for the other reductions. 

Does this mean that Directed Steiner Tree is the ``easier'' problem?
It is important to note that this is only with respect to improving the state-of-the-art
to a polynomial-time $n^{o(1)}$-approximation.
It would
also be consistent with current knowledge if Santa Claus admitted a
better approximation rate than Directed Steiner Tree. Indeed, the strongest known hardness
bound for Santa Claus is only $2$~\cite{DBLP:journals/sigecom/BezakovaD05}, whereas DST
has a $\log^{2-\varepsilon}k$ hardness bound for every fixed
$\varepsilon>0$~\cite{DBLP:conf/stoc/HalperinK03}.\footnote{The Santa Claus
bound assumes $\mathrm{P}\ne\mathrm{NP}$. The DST bound assumes that
NP has no zero-error randomized algorithms running in quasi-polynomial
time. Here $k$ is the number of terminals.}
This is not a contradiction, since the reduction in
Theorem~\ref{thm:main} incurs a superlogarithmic approximation loss.


\paragraph{Implication for \texorpdfstring{$R\|C_{\max}$}{R||Cmax}.}
In unrelated-machine makespan minimization, often denoted by $R\|C_{\max}$,
we are given jobs $J$, machines $M$, and processing times $p_{ij}$ for
each job $j$ on each machine $i$. The goal is to find an assignment
$\sigma:J\to M$ minimizing the makespan
$\max_{i\in M}\sum_{j:\sigma(j)=i}p_{ij}$.
In the \emph{two-size} case, all finite processing times belong to a
single set $\{p,q\}$; $\infty$ denotes a forbidden job--machine pair.
A job may have different finite sizes on different machines.

Bamas, Lindermayr, Megow, Rohwedder, and
Schl\"oter~\cite[Theorem~2 and Appendix~C.2]{DBLP:conf/soda/BamasLMRS24}
show that an $\alpha$-approximation for two-value Santa Claus is
equivalent to a $(2-1/\alpha)$-approximation for two-size
$R\|C_{\max}$, for $\alpha\ge2$. The reduction has polynomial size
independently of $\alpha$, so combining it with our reduction gives
the following consequence.\footnote{\label{fn:two-values}The two-value form
$\{0,1/d,1\}$ at target $1$ and the $\{0,1,\infty\}$ form at target
$d$ are equivalent under the standard capping and rescaling of large
values; see
\cite[Appendix~C.2]{DBLP:conf/soda/BamasLMRS24}.
For the Santa Claus instances obtained in Section~\ref{sec:three-values}, whose optimum is $d$ on
feasible inputs, replace $\infty$ by $d$ and divide by $d$.
This maps target $d/\alpha$ to $1/\alpha$ for every $\alpha\ge1$.}

For a Santa Claus instance obtained in Section~\ref{sec:three-values} with $N$ players plus items,
the scheduling reduction creates $O(N^2)$ jobs and machines. After a
common rescaling, its finite processing times are $1$ and $d$, where
$d\le N$ is the branching factor used in the construction; see
\cite[Lemma~12 and Appendix~C.2]{DBLP:conf/soda/BamasLMRS24}.

\begin{corollary}\label{cor:makespan}
Suppose two-size $R\|C_{\max}$ has a polynomial-time
$(2-\delta(N))$-approximation
for $\delta$ nonincreasing with $\delta(N)=1/N^{o(1)}$,
where $N$ is the number of jobs plus
machines. Then $\DST$ has a polynomial-time
subpolynomial approximation.
\end{corollary}

Note that obtaining a polynomial-time $(2-\delta)$-approximation
for some constant $\delta>0$ is a well-known open problem
\cite{DBLP:conf/soda/BamasLMRS24, lenstra1990approximation}.

\subsection{Related work}\label{sec:related}

There are many other problems that exhibit a similar pattern in approximation
rates in polynomial and quasi-polynomial time such as \emph{Robust $s$--$t$ Path}~\cite{li_et_al:LIPIcs.ICALP.2024.106}, \emph{Robust Bipartite
Perfect Matching}, and others highlighted in the dynamic-programming and randomized-rounding framework
in~\cite{DBLP:journals/corr/abs-2511-03490}. This paper gives a general framework that achieves polylogarithmic
budget violations in quasi-polynomial time and $O(n^\varepsilon)$
violations in polynomial time for each fixed $\varepsilon>0$. Loosely speaking, this framework applies to problems that have a dynamic programming structure that needs to be satisfied exactly, combined with packing constraints that can be satisfied approximately.

Another very general problem in this area is \emph{Degree-bounded Directed Steiner Tree} which adds vertex-specific upper
bounds on out-degrees to the minimum-cost DST objective.
Guo, Kortsarz, Laekhanukit, Li, Vaz, and
Xian~\cite{DBLP:journals/algorithmica/GuoKLLVX22} give a quasi-polynomial-time
bicriteria approximation with polylogarithmic losses in both cost and
degree bounds. \cite{DBLP:journals/corr/abs-2511-03490}
extend this type of guarantee to polynomial time with
$O(n^\varepsilon)$ losses for every fixed $\varepsilon>0$.
Our $\ArbUB$ problem isolates the degree requirement without the cost.
In this way, the reduction from DST to $\ArbUB$ shows that the cost
constraint is not harder than the degree constraints, when each is
considered in isolation, with respect to subpolynomial approximability.

For many of these problems, it is considered an important question to obtain a subpolynomial approximation in polynomial time. A related problem with notable progress is the \emph{Submodular Orienteering} problem. The goal is to find a directed
$s$--$t$ walk of bounded length maximizing a nonnegative monotone
submodular function of the visited vertices, given by a value oracle.
Chekuri and P\'al~\cite{DBLP:conf/focs/ChekuriP05} gave a logarithmic approximation
in quasi-polynomial time using the so-called Recursive Greedy algorithm. This remained the state-of-the-art until recently.
Rohwedder and Zenklusen~\cite[Appendix~A]{DBLP:journals/corr/abs-2609-15539} obtained
an $O(n^\varepsilon)$-approximation in polynomial time for every fixed
$\varepsilon>0$. 
The problem is closely connected to Directed Steiner Tree:
They share similar algorithmic techniques and both problems
generalize the undirected Group Steiner Tree problem, see e.g.~\cite{DBLP:conf/focs/ChekuriP05}.
Very recently, a $2^{O(\sqrt{\log n \log \log n})}$-approximation in polynomial-time for Submodular Orienteering was given in~\cite{rohwedder2026approximating}. However, the techniques are not known to extend to DST, DTM, or Santa Claus.



\subsection{Overview of techniques}

We first self-reduce DST to instances with polynomially bounded integer
edge costs, losing only a constant factor. A standard height reduction further gives a layered DST instance
of height $h$, at a cost increase of $O(hk^{1/h})$. We think of $h$
as a very slowly growing, but unbounded, function of $n$. Both
arborescence reductions start from this instance.

For the reduction to $\ArbLB$, each vertex represents a subtree of
the layered graph with a cost budget, a number of terminals it should
cover, and a required number of children. An approximate solution
may retain only a fraction of the children of each vertex, and hence
only a fraction of the terminals. Over $h$ layers, the approximation
factor is roughly raised to the power $h$. Choosing $h$ growing sufficiently
slowly as a function of $n$ preserves subpolynomial approximation.
The reduction to $\ArbUB$ uses similar ideas.

We next simplify the degree requirements of the $\ArbLB$ instance.
For a carefully chosen $d$, we replace each vertex of positive
requirement $d_v$ by a local $d$-ary tree with roughly $d_v$ leaves.
Its internal vertices have requirement $d$. This establishes that all
degree requirements are $0$, $1$, or $d$.

The reduction from $\ArbLB$ to Santa Claus follows a well-known
construction~\cite{DBLP:conf/stoc/BateniCG09,DBLP:conf/stoc/BamasR23}:
vertices are replaced by players and items, and values are determined
by the graph structure and degree requirements.
Finally, the reduction from $\ArbUB$ to $\DTM$
uses that an instance of $\DTM$ with logarithmic height
restricts solutions to polylogarithmic out-degree, mimicking
the constraints of $\ArbUB$.

\section{Preliminaries}\label{sec:prelim}

For DST, write $n=|V|$ and $k=|K|$. We assume $k\ge2$ and that every
terminal is reachable from $r$. We use base-$2$ logarithms.
In Santa Claus allocations, we allow items to remain unassigned.

For Santa Claus with values in $\{0,1,\infty\}$, an infinite optimum
can be detected by finding a matching of infinite-valued incidences
that covers all players. Otherwise,
every allocation leaves some player with only unit-valued items, so
its minimum utility is at most $|J|$. Replacing every
$\infty$ by $|J|+1$ then preserves the value of every allocation.
In particular, $\SCthree\spred\SC$, with no approximation loss.

We express approximation rates as functions of the number of vertices
for DST and the arborescence problems, the number of players plus items
for Santa Claus, and the number of jobs plus machines for scheduling.

A function $\rho: \mathbb N \rightarrow [1,\infty)$ is \emph{subpolynomial} if
$\log\rho(N)=o(\log N)$. We assume approximation bounds to be nondecreasing and at least $2$. 

\subsection{Integer edge costs}

\begin{lemma}\label{lem:integer-costs}
A polynomial-time $R(n)$-approximation algorithm for DST with edge costs in
$\{0,1,\ldots,n\}$ implies a polynomial-time $2R(n)$-approximation
for DST with arbitrary nonnegative rational edge costs.
\end{lemma}
\begin{proof}
Detect if there is a zero-cost solution by checking reachability using only zero-cost edges.
Otherwise, guess the largest positive edge cost $w$ in
the optimal solution, delete all edges
of cost greater than $w$ and replace each remaining cost value by
\[
 c_w(e)=\left\lceil\frac{n\,c(e)}w\right\rceil.
\]
These costs are integers between $0$ and $n$. Skip guesses that make
a terminal unreachable, run the given algorithm on the others, and
return the resulting solution of least original cost.

For an optimal out-tree $T$, one guess equals its largest edge cost.
Then $T$ survives, $w\le\OPT(G)$, and $|E(T)|\le n-1$, so
\[
 c_w(T)\le\frac n w\OPT(G)+n-1
          \le\frac{2n}{w}\OPT(G).
\]
If $F$ is the algorithm's solution for this guess, then
$c(F)\le(w/n)c_w(F)\le2R(n)\OPT(G)$.
There are at most $|E|$ guesses, each with the same vertex and terminal
sets.
\end{proof}

The other reductions also use only small numerical data. For
$\ArbLB$ and $\ArbUB$, we can assume without loss of generality that out-degree bounds at most $n-1$.
The Santa Claus construction in Section~\ref{sec:lb-sc} uses only
$0$, $1$, and numbers coming from degree bounds in $\ArbLB$. In
Section~\ref{sec:three-values}, the values can be written as
$\{0,1,d\}$ for an integer $d$ no larger than the number of items.

\subsection{Height reduction and layered instances}

The following lemma describes the layered instances of $\DST$ used by both
arborescence reductions. Similar height-reduction and layering
constructions appear in
\cite{DBLP:journals/algorithmica/Zelikovsky97,DBLP:journals/jco/CalinescuZ05,DBLP:journals/corr/abs-1111-5473}.

\begin{lemma}\label{lem:layering}
Let $(G,r,K,c)$ be a DST instance with nonnegative rational edge costs,
$n=|V(G)|$, and $k=|K|\ge2$, with every terminal reachable from $r$.
For every integer $1\le h\le\lceil\log_2 n\rceil$, one can construct
in polynomial time a DST instance $(H_h,r,K,c_H)$ with disjoint layers
$V_0,\ldots,V_h$ such that
\begin{equation}\label{eq:normal-form}
 V_0=\{r\},\qquad V_h=K,
 \qquad E(H_h)\subseteq\bigcup_{i=1}^h V_{i-1}\times V_i.
\end{equation}
Here the terminal vertices of $H_h$ are identified with those of $G$.
The instance has $O(nh)$ vertices and $O(n^2h)$ edges, and
\begin{equation}\label{eq:layer-opt}
 \OPT(H_h)\le O(hk^{1/h})\,\OPT(G).
\end{equation}
Every edge of $H_h$ represents a directed path in $G$ of the same
cost. Thus any rooted subgraph of $H_h$ can be expanded into $G$ in
polynomial time without increasing its cost or losing a reached terminal.
If the costs of $G$ are integers in $\{0,\ldots,n\}$, then all costs
of $H_h$ are integers in $\{0,\ldots,n^2\}$.
\end{lemma}

\begin{proof}
Attach a private leaf $t'$ to each original terminal $t$ via a zero-cost edge, and
make these leaves the new terminals. Denote the augmented graph by
$G'$. This does not change the optimum. Compute shortest-path
distances in $G'$. Take $V_0=\{r\}$, a copy of every vertex of $G'$
in each intermediate layer, and only the private terminals in $V_h$.
Identify the last-layer copy of $t'$ with $t\in K$.
Between $u\in V_{i-1}$ and $v\in V_i$, add an edge whenever their
underlying vertices $\bar u,\bar v$ are connected by a directed path
in $G'$, and set
\[
 c_H(u,v)=\dist_{G'}(\bar u,\bar v).
\]
This gives $O(nh)$ vertices and $O(n^2h)$ edges. If
the original costs are integers at most $n$, a shortest simple path
uses at most $n-1$ original edges and one private zero-cost edge,
so its cost is an integer at most $n^2$.

By the height-reduction bound~\cite[Theorem~1]{DBLP:journals/corr/abs-1111-5473}, the metric
closure of $G'$ contains a tree reaching all terminals, of depth at
most $h$ and cost at most $O(hk^{1/h})\OPT(G)$. Since
$\dist_{G'}(v,v)=0$, each shortcut branch can be padded to length $h$
by staying at the same underlying vertex. The resulting layered
subgraph reaches all terminals and has cost at most
$O(hk^{1/h})\OPT(G)$, proving \eqref{eq:layer-opt}.

Conversely, expand each selected edge of $H_h$ into its shortest
path in $G'$ and delete the private leaves. Mapping $t'$ back to $t$
turns each such path into a path in $G$ of the same cost, possibly
of length zero. The union reaches the corresponding terminals, and
counting repeated edges only once cannot increase its cost.
\end{proof}

\section{DST to degree-lower-bounded arborescences}\label{sec:lb}

In this section we prove the following theorem.

\begin{theorem}\label{thm:dst-lb}
Suppose $\ArbLB$ admits a polynomial-time $\rho(N)$-approximation,
where $N$ is the number of vertices and $\rho\ge2$ is nondecreasing.
There is an absolute constant $C$ such that, for every integer
$1\le h\le\lceil\log_2 n\rceil$, there is a polynomial-time algorithm
for DST on $n$ vertices with approximation ratio
\[
 O\!\left(hn^{1/h}\log n
       [C\rho(n^C)\log n]^h\right).
\]
In particular, $\DST\spred\ArbLB$.
\end{theorem}

By Lemma~\ref{lem:integer-costs}, it suffices to consider a DST instance
$(G,r,K,c)$ with edge costs in $\{0,\ldots,n\}$, at the expense of a
factor of $2$ in the approximation ratio. We fix a height
$1\le h\le\lceil\log_2 n\rceil$ and apply
Lemma~\ref{lem:layering}. The resulting graph $H$ has consecutive
layers $V_0=\{r\},V_1,\ldots,V_h=K$, with $O(nh)$ vertices and
$O(n^2h)$ edges. Its integer edge costs $c_H$ are at most $n^2$, and
\[
 \OPT(H)\le O(hk^{1/h}) \cdot \OPT(G).
\]
Any rooted subgraph of $H$ can be expanded into $G$ without increasing
cost or losing a reached terminal.

We can assume $\OPT(H) \geq 1$ since otherwise the problem can be solved trivially. Using the standard guessing or binary search techniques, we assume we are given a budget $B \geq \OPT(H)$, and our approximation ratio is defined against the budget $B$. 

Let $D=1+\lfloor\log_2 k\rfloor$.  We first show how to find a tree of cost at most $B$ reaching at least
$k/(4\alpha D)^h$ terminals, where $\alpha$ is the approximation factor of the
$\ArbLB$ algorithm. We will then repeat this procedure on the terminals not yet reached.

\paragraph{The $\ArbLB$ instance.} 
For every $1\le i<h, u\in V_i$ and integers
\[
0\le b\le B,\qquad 1\le q,d\le k,
\] we create a vertex 
$X(u,b,q,d)$. 
Intuitively, selecting $X(u,b,q,d)$ corresponds to choosing a subtree
rooted at $u$ of cost at most $b$ that reaches $q$ terminals and has
$d$ children. We will allow a loss in the number of terminals reached,
while preserving the cost bound.

For layer $0$, recall we have $V_0 = \{r\}$. We only create vertices $X(r,b,k,d)$ for all $0\le b\le B$ and $1\le d\le k$. That is, we fix the third parameter $q$ to $k$. For layer $h$, we have $V_h = K$. We create a vertex $X(t, 0, 1, 0)$ for every $t \in K$. That is, we fix $b = 0, q = 1$ and $d = 0$. 

For every vertex $X(u, b, q, d)$ we created, its degree lower bound in the $\ArbLB$ instance is $d$. Finally, we add a root $r_0$ to the $\ArbLB$ instance, of degree lower bound $1$.

Now, we describe the edges of the $\ArbLB$ instance. For each edge $(u,v)$ of $H$, we add an edge from some
$X(u,b,q,d)$ to some $X(v,b',q',d')$ if
\begin{equation}\label{eq:lb-budget-transition}
 d\bigl(c_H(u,v)+b'\bigr)\le b,
 \quad \text{and} \quad 4Dd\,q'\ge q.
\end{equation}
The first condition bounds the cost of each child subtree,
including its connecting edge, by $b/d$. The second requires each
child to cover at least $q/(4Dd)$ terminals.
This perhaps seems unnatural,
so let us elaborate on it. Recall that we intuitively
want to count the number of terminals across different subtrees. Using degree lower bounds to count this works well only if each subtree covers roughly the same
number of terminals. In
general, we use that at least $q/D$ many terminals
are covered by subtrees with the same rounded terminal count and then the degree is representative of the number
of terminals covered. The extra divisor of $4$ is for
rounding.

The special root $r_0$ has edges to vertices $X(r, B, k, d)$ for all $1 \leq d \leq k$. \medskip

\paragraph{Completeness.}
Let $T$ be a tree of cost at most $B$ reaching all terminals, with no
other leaves. For each vertex $u$ of $T$, let $b_u$ be the cost of its
subtree and $q_u$ the number of terminals in that subtree.

Now focus on each internal vertex $u$ in $T$. We describe a procedure to select a subset of $u$'s children. Group the children according to their terminal count geometrically: $v$ belongs to group $j$ if $q_v\in[ 2^j,2^{j+1})$. Therefore, there are at most $\lceil\log k\rceil \leq D$ groups. One group of subtrees contains at least $q_u/D$ terminals in total. Then we choose the cheapest half of this group, rounding up, where the cost of
a child $v$ is $c_H(u,v)+b_v$. 

Let $d_u$ be the number of subtrees (equivalently, children) we choose for $u$. We prove the following claim:
\begin{claim}
Each chosen subtree has cost at most $b_u/d_u$, and the chosen child $v$ satisfies $q_v>\frac{q_u}{4Dd_u}$.
\end{claim}
\begin{proof}
	At least $d_u$ subtrees in the chosen group
	cost at least as much as the most expensive chosen subtree, and their total
	cost is at most $b_u$. So, each chosen subtree has cost at most $b_u/d_u$. Assume the chosen group is group $j$. The second statement follows from that, the chosen group covers at least $q_u/D$ terminals, and the number of terminals covered by each subtree of child group $j$ is in $[2^j, 2^{j+1})$, i.e., within
    a factor of two. The second factor of $2$ is lost
    due to selecting only half of the group.
\end{proof}
If $u$ is a terminal in $T$, then we have no children to choose and let $d_u = 0$. 

From the above claim, if $v$ is a chosen child of $u$, both conditions in \eqref{eq:lb-budget-transition} hold for the vertices $X(u, b_u, q_u, d_u)$ and $X(v, b_v, q_v, d_v)$. Therefore, we can construct a tree for the $\ArbLB$ instance using the chosen children recursively: an edge $(u, v)$ in $T$ survives if $v$ is a chosen child of $u$. Then, we focus on the weak connected component formed by the survived edges containing the root $r$ of $T$; this is a subtree. We replace each vertex $u$ in the subtree by the vertex $X(u, b_u, q_u, d_u)$ in the $\ArbLB$ instance. Finally, we add the root $r_0$ and the edge from $r_0$ to $X(r,B,q_r = k,d_r)$. So, the resulting tree is a valid solution to the instance. 

\Needspace{6\baselineskip}
\paragraph{Soundness: Recovering a partial Steiner tree.}
Consider an $\alpha$-approximate $\ArbLB$ solution $\tilde T$. We prune the tree $\tilde T$ so that the number of children of any vertex $(u, b, q, d)$ in the tree is precisely $\lceil d/\alpha \rceil$ and $1$ at $r_0$. We then consider the tree $\tilde T \setminus r_0$. For every edge from $X(u, b, q, d)$ to $X(v, b', q', d')$ in the tree, we define its cost to be $c_H(u,v)$. A vertex $X(u, b, q, d)$ is a terminal if $u$ is a terminal. 

\begin{lemma}
	$\tilde T \setminus r_0$ has cost at most $B$ and covers at least $q/(4\alpha D)^{h}$ terminals.
\end{lemma} 
\begin{proof}
	For a vertex $X(u, b, q, d)$ in $\tilde T \setminus r_0$, we say $b, q$ and $d$ are its $b$-value, $q$-value and $d$-value respectively.
	
	We first consider the cost of $\tilde T \setminus r_0$. Suppose a vertex in the tree has $b$-value $b$ and $d$-value $d$. Then it has at most $\lceil d/\alpha\rceil \leq d$ children, the $b$-value $b'$ of every child satisfies $d(c + b') \leq b$, where $c$ is the cost of the edge to the child. Therefore, the total $b$-value of its children, plus the total cost of its child edges, is at most $b$. Then it is easy to see that the total cost of all edges in $\tilde T \setminus r_0$ is at most the $b$-value of the root, which is at most $B$. 
	
	Now we analyze the number of terminals covered.  Assuming the values of a vertex are $d$ and $q$. Then it has $\lceil{d/\alpha\rceil}$ children, each with $q$-value at least $q/(4Dd)$. So, the total $q$ value of its children is at least $d/\alpha \cdot q/(4Dd) = q/(4 \alpha D)$. Finally, the $q$-value of every leaf (which is a terminal) is $1$. Using that $\tilde T \setminus r_0$ has $h$ levels of edges, and that the $q$-value of its root is $k$, we have that the number of terminals covered by $\tilde T$ is at least $k/(4 \alpha D)^h$.
\end{proof}

Then, we project the tree $\tilde T \setminus r_0$ to the graph $H$ to obtain a subgraph with cost at most $B$, and covering at least $k/(4 \alpha D)^h$ terminals, in a natural way: the vertex $(u, b, q, d)$ is mapped to $u$ in $H$. It is possible that two vertices are mapped to the same vertex in $H$. So the resulting projected graph might not be a tree. However, it is crucial that every terminal $t \in K$ has only one pre-image in the $\ArbLB$ instance, which is $(t, 0, 1, 0)$. So, the projected sub-graph contains $k/(4 \alpha D)^h$ terminals. We only keep an out-tree to the terminals in the sub-graph, which can only decrease the cost.

\paragraph{Repetition and approximation ratio.}

Each constructed graph has at most $O(|V(H)|(B+1)k^2)$ vertices,
where $k$ is the initial number of terminals. Since $B\le hkn^2$,
$k\le n$, and $h\le\lceil\log_2 n\rceil$, this is at most $n^C$
for an absolute constant $C$.

By either binary-search on $B$ or simply trying all values of $B$, we obtain an algorithm that outputs a solution of cost at most $\OPT(H)$, that covers at least $k/(4\alpha D)^h$ terminals. Repeating this procedure $O(\min\{(4\alpha D)^h \log k, k\})$ times, we obtain an algorithm for DST with approximation ratio $O((4\alpha D)^h \log k)$ for the layered instance. Taking the $O(hk^{1/h}) = O(h n^{1/h})$ factor lost by converting the instance into the $h$-layer instance, the final approximation ratio we obtain is $O(h n^{1/h}(4\alpha D)^h \log k)$.
 
 Notice that we can keep $D$ unchanged in all iterations, when the values of $k$ become smaller. Both $D$ and $\log k$ are $O(\log n)$. For a sufficiently large constant $C > 0$, all the instances constructed have size at most $n^C$ and $4D \leq C \log n$. So, $\alpha \leq \rho(n^C)$, and the approximation ratio of the algorithm is 
\begin{align*}
	O\left(h n^{1/h} \log n \Big[C \rho (n^C) \log n\Big]^h\right),
\end{align*}
which is precisely the ratio claimed in Theorem~\ref{thm:dst-lb}.

\paragraph{Subpolynomial implication.} To see why Theorem~\ref{thm:dst-lb} gives a subpolynomial implication, we assume $\rho(N) \leq 2^{\frac{\log N}{\beta(N)}}$, for some $\beta(N) = \omega(1) \cap O(\log N)$.  Then, the approximation ratio of the algorithm is 
\begin{align*}
	O\left(hC^h2^{(\log n)/h}(\log n)^{h+1}\cdot 2^{\frac{Ch \log n}{\beta(n^C)}}\right).
\end{align*}
If we set $h = \max\{1,\lfloor \sqrt{\beta(n^C)} \rfloor\}$, then the approximation ratio is 
\begin{align*}
	2^{O\left(\frac{\log n}{\sqrt{\beta}} + \sqrt{\beta} \log \log n\right)} = 2^{o(\log n)},
\end{align*}
where we used $\beta = \beta(n^C)$. 
This proves $\DST\spred\ArbLB$.

\section{Two positive degree requirements}
\label{sec:degree-normalization}

Section~\ref{sec:lb} reduces DST to $\ArbLB$ with vertex-specific
degree requirements. We now give a self-reduction from $\ArbLB$ to $\ArbLB$ with degree requirements in $\{0, 1, d\}$ for some global parameter $d$. This is needed for reduction of the problem to Santa Claus in the next section. 
A related reduction was given by Bamas, Garg, and Rohwedder~\cite[Section~4.2]{DBLP:journals/corr/abs-2007-09116}. The structure they enforce guarantees only a degrees of $0,1,$ or at least some large number (that may
differ from vertex to vertex).  

\begin{theorem}\label{thm:degree-normalization}
Fix an integer $t\ge1$. Given a feasible $\ArbLB$ instance on $n\ge2$
vertices, one can construct in polynomial time a feasible $\ArbLB$
instance with $O(n^2)$ vertices and degree requirements
$d_v\in\{0,1,d\}$, where $d=\lceil n^{1/t}\rceil$.
For every $\alpha\ge1$, an $\alpha$-approximate solution to the new
instance yields a $d\alpha^t$-approximate solution to the original
instance in polynomial time.
\end{theorem}

We now describe the construction for the proof of the theorem.  Let $G$ be the original graph, with root $r$ and degree requirements $d_v$. We assume $d_r \geq 1$ and there are no edges entering $r$.  We also assume every vertex $v$ has out-degree at least $d_v$, since otherwise it can be removed. Fix an integer $t \geq 1$, and let $d=\lceil n^{1/t}\rceil$.

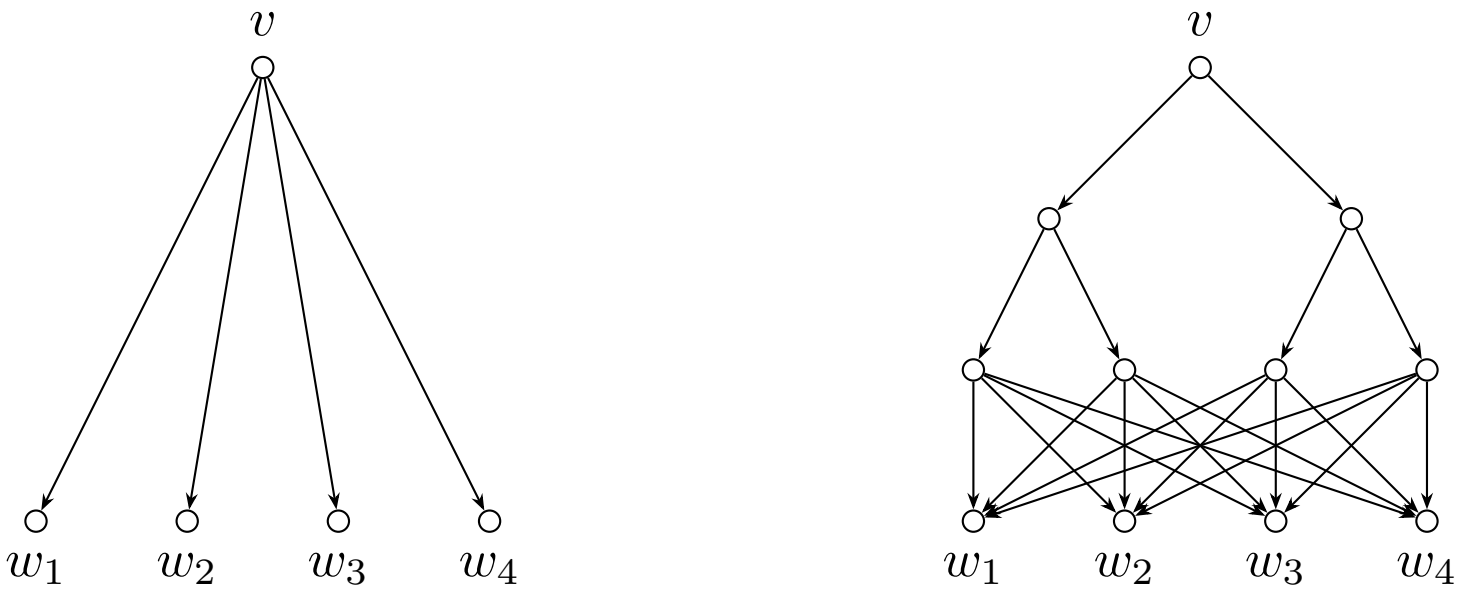
\begin{figure}[t]
\centering
\begin{tikzpicture}[x=1cm,y=1cm,
  vertex/.style={circle,draw=black,fill=white,inner sep=0pt,minimum size=4pt},
  every label/.style={font=\small},
  >={Stealth[length=1.1mm,width=.8mm]}]
 \node[vertex,label=above:{$v$}] (v) at (-4.1,2.2) {};
 \foreach \i/\xx in {1/-5.6,2/-4.6,3/-3.6,4/-2.6} {
  \node[vertex,label=below:{$w_\i$}] (w\i) at (\xx,-.8) {};
  \draw[->,thin] (v) -- (w\i);
 }
 \node[vertex,label=above:{$v$}] (r) at (2.1,2.2) {};
 \node[vertex] (a1) at (1.1,1.2) {};
 \node[vertex] (a2) at (3.1,1.2) {};
 \draw[->,thin] (r) -- (a1);
 \draw[->,thin] (r) -- (a2);
 \foreach \i/\xx/\parent in {1/.6/a1,2/1.6/a1,3/2.6/a2,4/3.6/a2} {
  \node[vertex] (z\i) at (\xx,.2) {};
  \node[vertex,label=below:{$w_\i$}] (u\i) at (\xx,-.8) {};
  \draw[->,thin] (\parent) -- (z\i);
 }
 \foreach \i in {1,...,4} {
  \foreach \j in {1,...,4} {
   \draw[->,thin] (z\i) -- (u\j);
  }
 }
\end{tikzpicture}
\caption{A vertex $v$ of requirement $4$ and its four out-neighbors
(left), and its replacement for $d=2$ (right). The three internal
vertices of $T_v$ have requirement $2$; its four leaves have
requirement $1$ and are adjacent to every original out-neighbor.
The arborescence condition forces them to choose distinct children.}
\label{fig:degree-normalization}
\end{figure}

For every vertex $v$ in the original graph with $d_v>0$ we perform the following operation. Create a perfect directed $d$-ary tree
$T_v$ of height $\ell_v=\lfloor\log_d d_v\rfloor$ in which every internal vertex has $d$ children and all leaves have
depth $\ell_v$. So, the tree has $d^{\lfloor\log_d d_v\rfloor}$ leaves. All edges are directed away from the root. We identify the root of $T_v$ with $v$,  give its internal vertices requirement $d$ and leaves
requirement $1$. For every original edge $(v,w)$, we add an edge from each leaf of
$T_v$ to $w$. See Figure~\ref{fig:degree-normalization} for an illustration of this operation.


\paragraph{Completeness.}
Take a feasible arborescence $T$ in $G$. At each included vertex $v$
with $d_v>0$, we keep $d^{\ell_v}\le d_v$ children and prune the
other child subtrees. Replace each remaining vertex $v$ in $T$ by $T_v$
and assign its children to the leaves of $T_v$, one per
leaf. Each internal vertex has $d$ children, and each leaf has one. Original vertices of requirement
$0$ remain leaves. The resulting graph is an arborescence satisfying all
requirements of the new instance.

\paragraph{Soundness.}
Now, let $F'$ be an $\alpha$-approximate solution to the new instance.
A local tree can be entered from outside only through its root.
Thus its intersection with $F'$, when nonempty, is connected and
contains its root. Within each $T_v$, an included
internal vertex has at least $d/\alpha$ children. Each included leaf has at least one
child, since its out-degree is at least
$\lceil 1/\alpha \rceil = 1$. We then contract the vertices in $T_v$ that are in $F'$ into $v$. Clearly, $v$ will have $(d/\alpha)^{\ell_v} > \frac{d_v}{d\alpha^t}$ children after the contraction. This proves the approximation guarantee of $d\alpha^t$. 

\paragraph{Size.}
For $d_v>0$, the local tree $T_v$ has at most
$2d^{\ell_v}\le2d_v<2n$ vertices. Each zero-requirement vertex
contributes one vertex. The new instance therefore has $O(n^2)$
vertices. Each original
edge gives at most $n$ edges, so there are $O(n^3)$ edges in total.

\section{Lower-bounded arborescences as Santa Claus}\label{sec:lb-sc}
\label{sec:three-values}

An $\ArbLB$ instance can be transformed into an equivalent Santa
Claus instance using a construction similar to that of
\cite{DBLP:conf/stoc/BateniCG09,DBLP:conf/stoc/BamasR23}. We include it for
completeness. Applying it to the instances from
Section~\ref{sec:degree-normalization} gives an instance of Santa
Claus using only values in $\{0,1,\infty\}$. The goal of this section is to prove:
\begin{proposition}\label{prop:lb-sc}
Given a feasible $\ArbLB$ instance on $n$ vertices with
$d_r>0$, one can construct a Santa Claus instance with at most $n$
players and $n-1$ items such that an $\alpha$-approximate allocation
yields an $\alpha$-approximate $\ArbLB$ solution.
In particular, $\ArbLB\spred\SC$.
If $d_v\in\{0,1,d\}$ for an integer $2\le d\le n$, the values can
be restricted to $\{0,1,\infty\}$ using one additional player and
$d$ additional items.
\end{proposition}

\begin{proof}
We then give the construction for the proof of the proposition. We can assume $d_r > 0$, there are no edges entering $r$, and the out-degree of every vertex is at least $d_v$.

\paragraph{Construction.}
For every $v$ with $d_v>0$, we create a player $p_v$ in the Santa Claus instance. For every vertex $u\ne r$,
we create an item $g_u$, that is called the private item of $u$. For every $v \neq r$ with $d_v > 0$, $g_v$ has value $1$ to $p_v$. For each arc $(v,u)$ with $d_v>0$, $g_u$ has value $1/d_v$ to $p_v$; notice that $u \neq r$ as $r$ does not have incoming edges. If a value for a player-item pair is not specified, then it is 0. 

Notice that the root player has no private item, and a vertex of requirement 0 has a private item but no player.

Figure~\ref{fig:lb-sc-construction} illustrates the construction.

\begin{figure}[t]
 \centering
 \includegraphics[width=\linewidth]{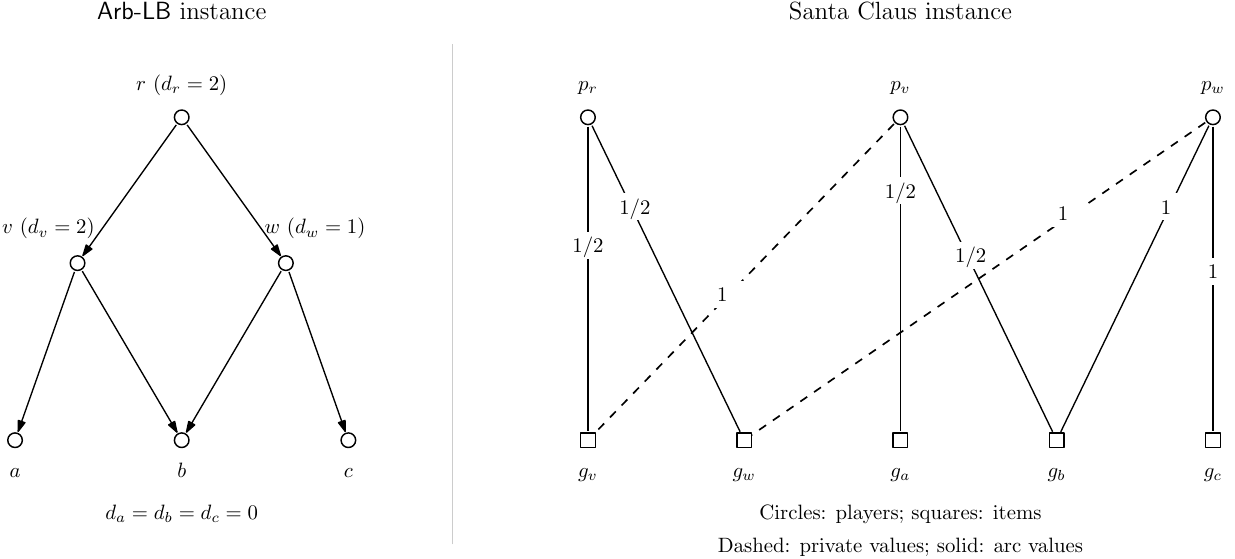}
 \caption{The reduction from $\ArbLB$ to Santa Claus.
 Left: an instance with $d_r=d_v=2$, $d_w=1$, and
 $d_a=d_b=d_c=0$.
 Right: a player $p_x$ for every vertex $x$ with $d_x>0$ and an
 item $g_y$ for every nonroot vertex $y$.
 Dashed incidences give each nonroot player $p_x$ value $1$ for
 its private item $g_x$. Solid incidences give $p_x$ value $1/d_x$
 for $g_y$ whenever $(x,y)$ is an arc; the labels show these values.
 All unshown player--item values are zero.
 The root player $p_r$ has no private item, while the
 zero-requirement vertices $a,b,c$ have items but no players.}
 \label{fig:lb-sc-construction}
\end{figure}

\paragraph{Completeness.}
Let $T$ be a feasible out-tree for the $\ArbLB$ instance. We assume every $v$ in $T$ has exactly $d_v$ children by pruning. For every vertex $v$ not in $T$ with $d_v > 0$, we let $p_v$ take the item $g_v$; so he gets a value of $1$. For every arc $(v, u)$ in $T$, we let player $p_v$ get the item $g_u$.  Since every $v$ in $T$ has out-degree  $d_v$ and every item he gets has value $1/d_v$, he gets a value of $1$. This is a valid allocation and every player gets a value of $1$. Moreover, for every $v$ not in $T$ with $d_v = 0$, the private item $g_v$ is not assigned to any player. 

\paragraph{Soundness.}
Focus on an allocation of minimum utility at least $1/\alpha$ for some $\alpha \geq 1$, where we discard all $0$-value assignments of items to players. If some item $g_u$ is assigned to some player $p_v$ with $u \neq v$, then we choose the arc $(v, u)$. Consider the graph formed by the set of all chosen edges and take the weakly-connected component $T$ containing the vertex $r$.  We prove that $T$ is an out-tree rooted at $r$, where every vertex $v$ has at least $d_v/\alpha$ children. 

Every vertex $u$ in $T$ except $r$ has in-degree at most $1$, since $g_u$ can only be assigned to one player. $r$ has in-degree $0$.  Therefore, $T$ must be an out-tree rooted at $r$, and every vertex except $r$ has in-degree exactly $1$. For every $v$ in $T$ with $d_v \geq 1$, the player $p_v$ gets a value of at least $1/\alpha$. Notice that $g_v$, if exists, is not assigned to $v$ since otherwise $v$ would not be in $T$. Therefore, at least $(1/\alpha)/(1/d_v) = d_v/\alpha$ private items of the other players are assigned to $v$. So, in tree $T$, $v$ has at least $d_v/\alpha$ children.  \medskip

So, we have proved Proposition~\ref{prop:lb-sc} for the reduction from unrestricted $\ArbLB$ instances. If additionally we have $d_v\in\{0,1,d\}$ for every vertex $v$, the construction uses only values in
$\{0,1/d,1\}$. We add an auxiliary player with $d$ new items that are worth value $1$ to this player and $0$ to all others. This will upper bound the optimum value by $d$. For all other player-item pairs, we change values $1/d$ to $1$, and values $1$ to $\infty$.  Due to the existence of the auxiliary player, a value of $\infty$ is equivalent to a value of $d$. Therefore, the new Santa Claus instance is equivalent to the original one, as it is obtained by scaling all item values by a factor of $d$.  This finishes the restricted case reduction of Proposition~\ref{prop:lb-sc} and thus the whole proposition. 
\end{proof}  

\begin{proof}[Proof of the unrestricted case of Theorem~\ref{thm:main}]
Proposition~\ref{prop:lb-sc} preserves the approximation factor and the constructed Santa Claus instance contains at most $n$ players and $n$ items. Combining it with Theorem~\ref{thm:dst-lb} gives
\eqref{eq:main-general-rate}, after increasing $C$ so that the number
of players plus items is bounded by $n^C$. The subpolynomial implication follows
from Theorem~\ref{thm:dst-lb}.
\end{proof}

Combining the restricted-value construction with
Theorem~\ref{thm:degree-normalization} gives the following consequence.

\begin{corollary}\label{thm:three}
Fix an integer $t\ge1$. Suppose Santa Claus with values in
$\{0,1,\infty\}$ admits a polynomial-time $\rho(N)$-approximation,
where $N$ is the number of players plus items and $\rho\ge2$ is
nondecreasing. Then there is a polynomial-time algorithm for
$\ArbLB$ on $n\ge2$ vertices with approximation ratio
\[
 \left\lceil n^{1/t}\right\rceil\rho(n^C)^t,
\]
for an absolute constant $C$. In particular,
$\ArbLB\spred\SCthree$.
\end{corollary}

If $d_r=0$, return the singleton tree rooted at $r$. Otherwise,
apply Theorem~\ref{thm:degree-normalization} with
$d=\lceil n^{1/t}\rceil$, followed by the restricted-value construction
of Proposition~\ref{prop:lb-sc}. There are $O(n^2)$ players and items.
An $\alpha$-approximate allocation gives a $d\alpha^t$-approximate
solution to the original instance. Taking $\alpha=\rho(n^C)$ proves
the stated ratio.

If $\rho$ is subpolynomial, choose $t$ tending to infinity slowly
enough that $t\log\rho(n^C)=o(\log n)$. Then
$d\rho(n^C)^t\le2n^{1/t}\rho(n^C)^t$ is subpolynomial.
Trying all integers $1\le t\le\lceil\log_2 n\rceil$ and returning
the arborescence with the smallest degree violation finds such a
choice in polynomial time. This proves $\ArbLB\spred\SCthree$.

\paragraph{Composition with the DST reduction.}
Fix $1\le h,t\le\lceil\log_2 n\rceil$.
Enlarge $C$ so that every intermediate $\ArbLB$ instance has at most
$n^C$ vertices and every resulting allocation instance has at most
$n^C$ players plus items. Applying Corollary~\ref{thm:three} with the
same parameter $t$ gives an $\ArbLB$ approximation factor of at most
\[
 2n^{C/t}\rho(n^C)^t.
\]
Substituting this bound for the oracle factor in the proof of
Theorem~\ref{thm:dst-lb} gives \eqref{eq:main-global-rate}.
Trying all pairs $(h,t)$ is polynomial-time. The subpolynomial
implication also follows by composing the two reductions, completing
Theorem~\ref{thm:main}.

\section{DST to degree-upper-bounded arborescences}\label{sec:ub}

In this section we prove the following theorem.

\begin{theorem}\label{thm:dst-ub}
Suppose $\ArbUB_{\log n}$ admits a polynomial-time $\rho(N)$-approximation,
where $N$ is the number of vertices and $\rho\ge2$ is nondecreasing.
There is an absolute constant $C$ such that, for every integer
$1\le h\le\lceil\log_2 n\rceil$, there is a polynomial-time algorithm
for DST on $n$ vertices with approximation ratio
\[
 O\!\left(hn^{1/h}
       [C\rho(n^C)\log n]^h\right).
\]
In particular, $\DST\spred\ArbUB_{\log n}\spred\ArbUB$.
\end{theorem}

By Lemma~\ref{lem:integer-costs}, it suffices to consider a DST instance
$(G,r,K,c)$ with edge costs in $\{0,\ldots,n\}$, at the expense of a
factor of $2$ in the approximation ratio. We fix a height
$1\le h\le\lceil\log_2 n\rceil$ and apply
Lemma~\ref{lem:layering}. The resulting graph $H$ has consecutive
layers $V_0=\{r\},V_1,\ldots,V_h=K$, with $O(nh)$ vertices and
$O(n^2h)$ edges. Its integer edge costs $c_H$ are at most $n^2$, and
\[
 \OPT(H)\le O(hk^{1/h})\,\OPT(G).
\]
Any rooted subgraph of $H$ can be expanded into $G$ without increasing
cost or losing a reached terminal.

We can assume $\OPT(H)\ge1$, since a zero-cost solution can be found
by reachability using only zero-cost edges. For now, suppose we are
given an integer budget $B\ge\OPT(H)$ with $B\le hkn^2$.
Such an upper bound exists because the union of one root-to-terminal
path for each terminal has cost at most $hkn^2$.
Let $D=1+\lfloor\log_2 B\rfloor$. We first show how to find a tree
reaching all terminals with cost at most $B(2\alpha D)^h$, where
$\alpha$ is the approximation factor of the $\ArbUB$ algorithm.
We will then try all budgets to obtain the claimed approximation ratio.

\paragraph{The $\ArbUB$ instance.}
For every $1\le i<h$, $u\in V_i$, and integer $0\le b\le B$,
we create a vertex $X(u,b)$. Intuitively, selecting $X(u,b)$
corresponds to choosing a subtree rooted at $u$ of cost at most $b$.
We will allow a loss in the cost bound, while preserving the set of
terminals reached.

For layer $0$, we create only $X(r,B)$, which is the root of the
$\ArbUB$ instance. For layer $h$, we create a single vertex $X(t,0)$
for every $t\in K$. These vertices form the prescribed leaf set
$\widehat K=\{X(t,0):t\in K\}$ and have upper degree bound $0$.
Every nonterminal vertex $X(u,b)$ has upper degree bound $D+1$.

We now describe the group vertices and edges of the instance.
For every nonterminal vertex $X(u,b)$ and integer $j\ge-1$ with
$\lfloor 2^j \rfloor\le b$, create a vertex $Y(u,b,j)$ and add an edge from
$X(u,b)$ to $Y(u,b,j)$.
Recall that we need to model a cost constraint using degree constraints. The challenge here is that only counting (via a degree) the number of subtrees is not sufficient if they differ a lot in their costs. Vertex 
$Y(u,b,j)$ corresponds to all subtrees of one specific rounded cost.
Bounding the number of subtrees (per rounded cost) suffices to 
bound the total cost. 
For a vertex $Y(u,b,j)$, we set
its upper degree bound to $k$ if $j=-1$ (intuitively,
for subtrees of rounded cost zero)
and $\lfloor b/2^j\rfloor$ if $j\ge0$.
For each edge $(u,v)$ of $H$, add an edge from $Y(u,b,j)$ to an
existing vertex $X(v,b')$ if
\begin{equation}\label{eq:ub-bucket}
 \lfloor 2^j \rfloor\le c_H(u,v)+b'<2^{j+1},
 \qquad c_H(u,v)+b'\le b.
\end{equation}
Thus, group $j$ contains child subtrees whose budgets, including the
costs of their connecting edges, lie in $[\lfloor 2^j \rfloor,2^{j+1})$.
In particular, group $-1$ connects precisely to vertices $X(v,0)$
for which $(u,v)$ is a zero-cost edge of $H$.
There are at most $D$ positive-cost groups and one zero-cost group
below each $X(u,b)$.

\begin{figure}[t]
 \centering
 \includegraphics[width=\linewidth]{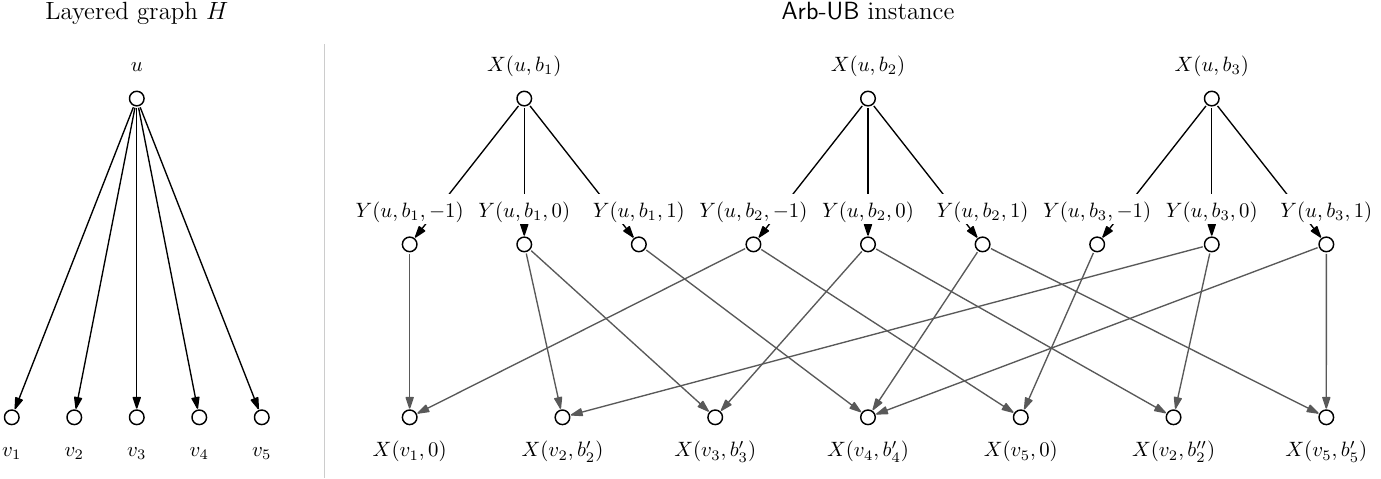}
 \caption{The construction of the $\ArbUB$ instance around a vertex $u$.
 Left: edges from $u$ to its out-neighbors in $H$.
 Right: three budget copies $X(u,b)$, each with three illustrative
 groups $Y(u,b,j)$, and selected child copies $X(v,b')$.
 An edge from $X(u,b)$ to $Y(u,b,j)$ exists for every integer
 $j\ge-1$ with $\lfloor 2^j \rfloor\le b$.
 An edge from $Y(u,b,j)$ to $X(v,b')$ exists precisely when
 $(u,v)\in E(H)$, $\lfloor 2^j\rfloor \le c_H(u,v)+b'<2^{j+1}$, and
 $c_H(u,v)+b'\le b$.
 Notice that $\lfloor2^{-1}\rfloor=0$, so group $-1$ contains exactly
 the zero-cost choices. Only some groups and edges are shown.}
 \label{fig:ub-construction}
\end{figure}

This finishes the construction of the $\ArbUB$ instance.
Note that it has $2h + 1 = O(\log n)$ layers.
Figure~\ref{fig:ub-construction} illustrates the construction.
The intuition is that, in a reference tree, the costs of the child
subtrees and their connecting edges sum to the parent's budget.
Grouping these costs geometrically lets us enforce an upper bound
on the number of children in each group. In an approximate solution,
each positive-cost group spends at most $2\alpha$ times the parent's
budget. Summing over the groups incurs a factor of $2\alpha D$
at each layer.

\paragraph{Completeness.}
Let $T$ be a tree of cost at most $B$ reaching all terminals, with no
other leaves. For each vertex $u$ of $T$, let $b_u$ be the cost of
its subtree. Represent each nonroot vertex $u$ by $X(u,b_u)$ and
the root by $X(r,B)$. In particular, each terminal $t$ is represented
by $X(t,0)$.

Now focus on an internal vertex $u$ of $T$, represented by $X(u,b)$.
For each child $v$ of $u$, define its cost, including its connecting
edge, to be $a_v=c_H(u,v)+b_v$. These costs sum to $b_u\le b$.
Route the edge to $X(v,b_v)$ through the unique group $Y(u,b,j)$
with $\lfloor 2^j \rfloor\le a_v<2^{j+1}$, in particular, $j=-1$ when $a_v=0$.
We use only group vertices through which at least one child is routed.

\begin{claim}
The resulting out-tree is a feasible solution to the $\ArbUB$ instance.
\end{claim}
\begin{proof}
Every child cost is at most $b$, so both conditions
in \eqref{eq:ub-bucket} hold. For $j\ge0$, each child in group $j$ has
cost at least $\lfloor 2^j \rfloor$, and all child costs sum to at most $b$, so this
group has at most $\lfloor b/\lfloor 2^j \rfloor\rfloor$ children. The zero-cost
group has at most $k$ children, because the child subtrees are
disjoint and each contains a terminal. Finally, $X(u,b)$ has at
most $D+1$ group children. Thus every upper degree bound is
respected. Subdividing the edges of $T$ through these group vertices
preserves the out-tree structure and gives leaf set exactly
$\widehat K$.
\end{proof}

\paragraph{Soundness: Recovering a Steiner tree.}
Consider an $\alpha$-approximate $\ArbUB$ solution $\widetilde T$.
Contract every group vertex into its parent. The resulting tree
$T_X$ consists of vertices $X(u,b)$; an edge from $X(u,b)$ to
$X(v,b')$ represents the edge $(u,v)$ of $H$ and is assigned
cost $c_H(u,v)$. Its leaves are exactly $\widehat K$.

\begin{lemma}
For every vertex $X(u,b)$ of $T_X$ with $u\in V_i$, its subtree
has cost at most $b(2\alpha D)^{h-i}$. In particular, $T_X$ has
cost at most $B(2\alpha D)^h$ and contains every vertex of
$\widehat K$.
\end{lemma}
\begin{proof}
We first bound the sum of the budgets of the children of $X(u,b)$,
plus the costs of their connecting edges. Each selected group
$Y(u,b,j)$ with $j\ge0$ has at most
$\alpha\lfloor b/\lfloor 2^j \rfloor\rfloor$ children.
By \eqref{eq:ub-bucket}, every such child contributes less than
$2^{j+1}$ to this sum. Hence the contribution of group $j$ is at most
\[
 \alpha\left\lfloor\frac{b}{\lfloor 2^j \rfloor}\right\rfloor 2^{j+1}
 \le 2\alpha b.
\]
Children routed through $Y(u,b,-1)$ contribute zero. There are at most
$D$ positive-cost groups in the graph, so, writing $\mathcal C(u,b)$
for the children of $X(u,b)$ in $T_X$, we obtain
\[
 \sum_{X(v,b')\in\mathcal C(u,b)}\bigl(c_H(u,v)+b'\bigr)
 \le 2\alpha Db.
\]

We now prove the cost bound by induction from layer $h$ upwards.
At layer $h$, every vertex is a terminal $X(t,0)$ and its subtree
has cost zero. For $i<h$, the induction hypothesis bounds the cost
of the subtree at $X(u,b)$ by
\begin{align*}
 \sum_{X(v,b')\in\mathcal C(u,b)}
 \bigl(c_H(u,v)+b'(2\alpha D)^{h-i-1}\bigr)
 &\le (2\alpha D)^{h-i-1}
 \sum_{X(v,b')\in\mathcal C(u,b)}\bigl(c_H(u,v)+b'\bigr)\\
 &\le b(2\alpha D)^{h-i}.
\end{align*}
Here we used $2\alpha D\ge1$. This also shows that every
zero-budget subtree has cost zero. Applying the bound at $X(r,B)$
proves the claimed total cost, and contracting group vertices
preserves all prescribed leaves.
\end{proof}

We project $T_X$ to $H$ by mapping each vertex $X(u,b)$ to $u$.
Different budget copies of the same vertex may merge, so the
projected subgraph need not be a tree. Nevertheless, it is rooted
at $r$, reaches every terminal, and has cost at most
$B(2\alpha D)^h$, since counting repeated edges only once cannot
increase the cost. Keeping an out-tree to the terminals can only
decrease the cost further.

\paragraph{Approximation ratio.}
Each constructed graph has $O(|V(H)|(B+1)D)$ vertices and
$O(|E(H)|(B+1)^2+|V(H)|(B+1)D)$ edges: each pair of parent and
child budgets determines at most one group. Since $B\le hkn^2$,
$k\le n$, and $h\le\lceil\log_2 n\rceil$, the number of vertices
is at most $n^C$ for an absolute constant $C$. All degree bounds
are at most $\max\{k,B,D+1\}$, so the construction has polynomial
encoding length. We may therefore take $\alpha=\rho(n^C)$.

Try every integer budget $1\le B\le hkn^2$. For each budget,
check that the oracle output is an out-tree rooted at $X(r,B)$,
has leaf set exactly $\widehat K$, and satisfies the upper degree
bounds within factor $\alpha$. Discard outputs that fail these
checks, recover a Steiner tree from every accepted output, and
return the tree of least cost. Completeness ensures that the
budget $B=\OPT(H)$ yields an accepted output. Soundness then gives
a tree of cost at most
\[
 \OPT(H)\bigl(2\rho(n^C)(1+\lfloor\log_2\OPT(H)\rfloor)\bigr)^h.
\]
The number of budgets is polynomial. Unlike the partial-tree
procedure in Section~\ref{sec:lb}, every accepted output reaches
all terminals, so no repetition on uncovered terminals is needed.

Finally, $D=O(\log n)$ for every budget considered. Combining the
factor $O(hk^{1/h})$ from height reduction with the factor of $2$
from cost normalization, and increasing $C$ if necessary, gives
\[
 O\!\left(hn^{1/h}[C\rho(n^C)\log n]^h\right),
\]
which is precisely the ratio claimed in Theorem~\ref{thm:dst-ub}.

\paragraph{Subpolynomial implication.}
As in Section~\ref{sec:lb}, suppose
$\rho(N)\le 2^{(\log N)/\beta(N)}$, where
$\beta(N)=\omega(1)$ and $\beta(N)=O(\log N)$.
Write $\beta=\beta(n^C)$ and choose an integer height
$h=\max\{1,\lfloor\sqrt{\beta}\rfloor\}$, which is in the allowed
range for sufficiently large $n$. The approximation ratio is then
\[
 2^{O\left((\log n)/h+h\log\log n+h(\log n)/\beta\right)}
 =2^{O\left((\log n)/\sqrt{\beta}
             +\sqrt{\beta}\log\log n\right)}
 =2^{o(\log n)}.
\]
The last equality uses $\beta\to\infty$ and $\beta=O(\log n)$.
If desired, we can avoid choosing a height from the approximation
bound by trying all $1\le h\le\lceil\log_2 n\rceil$ and returning
the solution of least original cost. This proves
$\DST\spred\ArbUB$.

\section{Upper-degree-bounded arborescences to directed telephone multicast}
\label{sec:ub-log-dtm}

In this section we prove the following theorem.
\begin{theorem}\label{thm:main-dtm}
Suppose $\DTM$ admits a polynomial-time $\rho(N)$-approximation,
where $N$ is the number of vertices and $\rho\ge2$ is nondecreasing.
There is an absolute constant $C$ such that, for every integer
$1\le h\le\lceil\log_2 n\rceil$, there is a polynomial-time algorithm
for $\ArbUBlog$ on $n$ vertices with approximation ratio
\[
       O\!\left(\rho(2n^2)(\log n)^2\right).
\]
In particular, $\ArbUB_{\log n}\spred\DTM$.
\end{theorem}

Let $(G,r,K,(d_v)_{v\in V})$ be an $\ArbUBlog$ instance, with
$n=|V|\ge2$ and height $\ell\le c_0\lceil\log_2 n\rceil$
for some constant $c_0$.
Recall that the height of a directed acyclic graph is the maximum number of edges
on a directed path.

We work under the promise that an exactly feasible out-tree exists.
Delete edges entering $r$ and edges leaving vertices in $K$ or
vertices with degree bound zero. Set the bounds at vertices of $K$
to zero, and replace every other bound $d_v$ by $\min\{d_v,n-1\}$.
These changes preserve all exactly feasible out-trees. A solution
respecting the modified bounds within a factor also respects the
original bounds within that factor. We continue to write $G$ and
$d_v$ for the modified instance, and put
\[
 \Delta=\max\{1,\max_{v\in V}d_v\}\le n-1.
\]

\paragraph{The multicast instance.}
For every vertex $v$ with $d_v>0$, create a private binary out-tree
$B_v$, rooted at a new vertex $a_v$, with exactly $d_v$ leaves,
$2d_v-1$ vertices, and height at most $\lceil\log_2d_v\rceil$.
Call its leaves \emph{ports}. If $d_v=1$, the tree consists of the
single vertex $a_v$, which is also its only port. If $d_v=0$, create
only $a_v$, with no ports or outgoing edges.
For every edge $(v,w)$ of $G$, add an edge from each port of $B_v$
to $a_w$. Together with the edges of the private trees, these edges
form a graph $\widehat G$. Its root is $a_r$, and its terminal set
is $\widehat K=\{a_t:t\in K\}$.

The only vertices that receive edges from outside their private
trees are the roots $a_v$. Thus, a port of $B_v$ can be informed
only after $a_v$ has been informed, or at the same time when the
port is $a_v$ itself. Since $G$ is acyclic and all private tree
edges point away from their roots, $\widehat G$ is also acyclic.

\paragraph{Completeness.}
Let $F^\star$ be an exactly feasible original out-tree, with leaf
set $K$. Its height is at most $\ell$. For each nonterminal vertex
$v$ of $F^\star$, assign its children injectively to the $d_v$ ports
of $B_v$. Include the paths from $a_v$ to the assigned ports and,
for each child $w$, the edge from its assigned port to $a_w$.
The selected edges form an out-tree rooted at $a_r$, with leaf set
$\widehat K$ and maximum out-degree at most two. Each original edge
is replaced by a path of length at most
$1+\lceil\log_2\Delta\rceil$, so the height of this expanded tree
is at most
\[
 \ell\bigl(1+\lceil\log_2\Delta\rceil\bigr).
\]

A binary out-tree of height $q$ can be informed within $2q$ rounds:
each vertex calls its children, one per round, in the first two
rounds after it becomes informed. These calls form a valid schedule
because every nonroot vertex receives just one call and calls its
own children only in later rounds. Consequently,
\begin{equation}\label{eq:ub-log-dtm-opt}
 \OPT(\widehat G,a_r,\widehat K)
 \le 2\ell\bigl(1+\lceil\log_2\Delta\rceil\bigr).
\end{equation}

\paragraph{Soundness: Recovering an out-tree.}
Consider any feasible multicast schedule of length $T$ on
$\widehat G$. For every informed gadget root $a_w\ne a_r$, retain
the call that first informs it. This call comes from a port of
some $B_v$; select the original edge $(v,w)$ as the parent edge
of $w$.

The root $a_v$ must have been informed strictly before $a_w$.
Therefore informing times strictly increase along the selected
original edges. Every selected vertex other than $r$ has exactly
one parent, and following parents backwards ends at $r$, since
$a_r$ is the only initially informed vertex. The selected edges
thus form an out-tree in $G$ rooted at $r$ and containing every
terminal. Delete nonterminal leaves until none remain. Since the
vertices of $K$ are sinks, the resulting tree $F$ has leaf set
exactly $K$.

Every original child selected for $v$ was first informed by a port
of $B_v$. There are $d_v$ such ports, each of which makes at most
$T$ calls. Pruning cannot increase degrees, so
\begin{equation}\label{eq:ub-log-dtm-degree}
 \outdeg_F(v)\le T d_v\qquad(v\in V(F)).
\end{equation}
For $d_v=0$, this also holds because $a_v$ has no outgoing edges.
The entire recovery procedure is polynomial-time.

\paragraph{Approximation ratio.}
The graph $\widehat G$ has at most $2n^2$ vertices. It has
$O(n^2)$ private tree edges, and each original edge gives at most
$n-1$ edges between gadgets, for a total of
$O(n^2+n|E|)$ edges. Hence it can be constructed in polynomial
time, including when the original degree bounds are encoded in
binary.

Run the multicast algorithm on $\widehat G$. By monotonicity of
$\rho$ and \eqref{eq:ub-log-dtm-opt}, its schedule has length
\[
 T\le 2\rho(2n^2)\,\ell
       \bigl(1+\lceil\log_2\Delta\rceil\bigr)
   =O\!\left(\rho(2n^2)(\log n)^2\right).
\]
Equation~\eqref{eq:ub-log-dtm-degree} gives the claimed
approximation ratio for $\ArbUBlog$. If $\rho(N)=N^{o(1)}$, then
$\rho(2n^2)(\log n)^2=n^{o(1)}$, proving the subpolynomial
implication.

\section{Conclusion}\label{sec:conclusion}

An interesting open direction is to extend these relations to more
problems. Relations to Robust $s$--$t$
Path and Robust Bipartite Perfect Matching would
be plausible candidates.

Bamas, Li, and Rohwedder~\cite[Section~7.2]{DBLP:journals/corr/abs-2511-03490}
give a highly nontrivial reduction from Santa Claus to Integer Generalized
Flow that preserves subpolynomial approximation. We observe that, with minor modifications,
their construction can instead use an $\ArbLB$ instance. This gives
$\SC\spred\ArbLB$. Together with the reductions proved in this paper,
it shows that Santa Claus, Santa Claus with values in $\{0,1,\infty\}$,
and $\ArbLB$ are equivalent with respect to polynomial-time
subpolynomial approximation. We omit the details of this adaptation
for brevity.

\section*{Acknowledgements}
The last author thanks Manolis Vasilakis for bringing
the Directed Telephone Multicast problem to his attention.

\section*{AI declaration}
The ideas for the reductions were obtained without
the use of AI.
The authors used AI to produce an initial writeup of the
formal proofs, which were then verified and polished
by the authors manually.

\bibliographystyle{plain}
\bibliography{dst_santa_references}

@inproceedings{DBLP:journals/corr/abs-2511-03490,
  author       = {{\'{E}}tienne Bamas and
                  Shi Li and
                  Lars Rohwedder},
  title        = {Randomized Rounding over Dynamic Programs},
  booktitle    = {Proceedings of {STOC}},
  pages        = {1857--1868},
  year         = {2026},
  url          = {https://doi.org/10.1145/3798129.3800892},
  doi          = {10.1145/3798129.3800892},
  bibsource    = {dblp computer science bibliography, https://dblp.org}
}

@inproceedings{DBLP:conf/soda/BamasLMRS24,
  author       = {{\'{E}}tienne Bamas and
                  Alexander Lindermayr and
                  Nicole Megow and
                  Lars Rohwedder and
                  Jens Schl{\"{o}}ter},
  title        = {Santa Claus meets Makespan and Matroids: Algorithms and Reductions},
  booktitle    = {Proceedings of {SODA}},
  pages        = {2829--2860},
  year         = {2024},
  url          = {https://doi.org/10.1137/1.9781611977912.100},
  doi          = {10.1137/1.9781611977912.100},
  bibsource    = {dblp computer science bibliography, https://dblp.org}
}

@article{DBLP:journals/corr/abs-2007-09116,
  author       = {{\'{E}}tienne Bamas and
                  Paritosh Garg and
                  Lars Rohwedder},
  title        = {The Combinatorial Santa Claus Problem or: How to Find Good Matchings
                  in Non-Uniform Hypergraphs},
  journal      = {CoRR},
  volume       = {abs/2007.09116},
  year         = {2020},
  url          = {https://doi.org/10.48550/arXiv.2007.09116},
  doi          = {10.48550/ARXIV.2007.09116},
  eprinttype   = {arXiv},
  eprint       = {2007.09116},
  bibsource    = {dblp computer science bibliography, https://dblp.org}
}

@inproceedings{DBLP:conf/stoc/BamasR23,
  author       = {{\'{E}}tienne Bamas and
                  Lars Rohwedder},
  title        = {Better Trees for Santa Claus},
  booktitle    = {Proceedings of {STOC}},
  pages        = {1862--1875},
  year         = {2023},
  url          = {https://doi.org/10.1145/3564246.3585174},
  doi          = {10.1145/3564246.3585174},
  bibsource    = {dblp computer science bibliography, https://dblp.org}
}

@inproceedings{DBLP:conf/stoc/BateniCG09,
  author       = {MohammadHossein Bateni and
                  Moses Charikar and
                  Venkatesan Guruswami},
  title        = {MaxMin allocation via degree lower-bounded arborescences},
  booktitle    = {Proceedings of {STOC}},
  pages        = {543--552},
  year         = {2009},
  url          = {https://doi.org/10.1145/1536414.1536488},
  doi          = {10.1145/1536414.1536488},
  bibsource    = {dblp computer science bibliography, https://dblp.org}
}

@article{DBLP:journals/sigecom/BezakovaD05,
  author       = {Ivona Bez{\'{a}}kov{\'{a}} and
                  Varsha Dani},
  title        = {Allocating indivisible goods},
  journal      = {SIGecom Exch.},
  volume       = {5},
  number       = {3},
  pages        = {11--18},
  year         = {2005},
  url          = {https://doi.org/10.1145/1120680.1120683},
  doi          = {10.1145/1120680.1120683},
  bibsource    = {dblp computer science bibliography, https://dblp.org}
}

@inproceedings{DBLP:conf/focs/ChakrabartyCK09,
  author       = {Deeparnab Chakrabarty and
                  Julia Chuzhoy and
                  Sanjeev Khanna},
  title        = {On Allocating Goods to Maximize Fairness},
  booktitle    = {Proceedings of {FOCS}},
  pages        = {107--116},
  year         = {2009},
  url          = {https://doi.org/10.1109/FOCS.2009.51},
  doi          = {10.1109/FOCS.2009.51},
  bibsource    = {dblp computer science bibliography, https://dblp.org}
}

@article{DBLP:journals/jco/CalinescuZ05,
  author       = {Gruia C{u{a}}linescu and
                  Alexander Zelikovsky},
  title        = {The Polymatroid Steiner Problems},
  journal      = {J. Comb. Optim.},
  volume       = {9},
  number       = {3},
  pages        = {281--294},
  year         = {2005},
  url          = {https://doi.org/10.1007/s10878-005-1412-9},
  doi          = {10.1007/S10878-005-1412-9},
  bibsource    = {dblp computer science bibliography, https://dblp.org}
}

@article{DBLP:journals/jal/CharikarCCDGGL99,
  author       = {Moses Charikar and
                  Chandra Chekuri and
                  To{-}Yat Cheung and
                  Zuo Dai and
                  Ashish Goel and
                  Sudipto Guha and
                  Ming Li},
  title        = {Approximation Algorithms for Directed Steiner Problems},
  journal      = {J. Algorithms},
  volume       = {33},
  number       = {1},
  pages        = {73--91},
  year         = {1999},
  url          = {https://doi.org/10.1006/jagm.1999.1042},
  doi          = {10.1006/JAGM.1999.1042},
  bibsource    = {dblp computer science bibliography, https://dblp.org}
}

@inproceedings{DBLP:conf/focs/ChekuriP05,
  author       = {Chandra Chekuri and
                  Martin P{\'{a}}l},
  title        = {A Recursive Greedy Algorithm for Walks in Directed Graphs},
  booktitle    = {Proceedings of {FOCS}},
  pages        = {245--253},
  year         = {2005},
  url          = {https://doi.org/10.1109/SFCS.2005.9},
  doi          = {10.1109/SFCS.2005.9},
  bibsource    = {dblp computer science bibliography, https://dblp.org}
}

@inproceedings{DBLP:conf/stoc/0001LL19,
  author       = {Fabrizio Grandoni and
                  Bundit Laekhanukit and
                  Shi Li},
  title        = {\emph{O}(log\({}^{\mbox{2}}\) \emph{k} / log log \emph{k})-approximation
                  algorithm for directed Steiner tree: a tight quasi-polynomial-time
                  algorithm},
  booktitle    = {Proceedings of {STOC} 2019},
  pages        = {253--264},
  year         = {2019},
  url          = {https://doi.org/10.1145/3313276.3316349},
  doi          = {10.1145/3313276.3316349},
  bibsource    = {dblp computer science bibliography, https://dblp.org}
}

@article{DBLP:journals/algorithmica/GuoKLLVX22,
  author       = {Xiangyu Guo and
                  Guy Kortsarz and
                  Bundit Laekhanukit and
                  Shi Li and
                  Daniel Vaz and
                  Jiayi Xian},
  title        = {On Approximating Degree-Bounded Network Design Problems},
  journal      = {Algorithmica},
  volume       = {84},
  number       = {5},
  pages        = {1252--1278},
  year         = {2022},
  url          = {https://doi.org/10.1007/s00453-022-00924-0},
  doi          = {10.1007/S00453-022-00924-0},
  bibsource    = {dblp computer science bibliography, https://dblp.org}
}

@inproceedings{DBLP:conf/stoc/HalperinK03,
  author       = {Eran Halperin and
                  Robert Krauthgamer},
  title        = {Polylogarithmic inapproximability},
  booktitle    = {Proceedings of {STOC}},
  pages        = {585--594},
  year         = {2003},
  url          = {https://doi.org/10.1145/780542.780628},
  doi          = {10.1145/780542.780628},
  bibsource    = {dblp computer science bibliography, https://dblp.org}
}

@article{DBLP:journals/corr/abs-2609-15539,
  author       = {Lars Rohwedder and
                  Rico Zenklusen},
  title        = {Strong and Compact Policies for Submodular Markov Decision Processes
                  via LP-Based Submodular Orienteering},
  journal      = {CoRR},
  volume       = {abs/2609.15539},
  year         = {2026},
  url          = {https://doi.org/10.48550/arXiv.2609.15539},
  doi          = {10.48550/ARXIV.2609.15539},
  eprinttype   = {arXiv},
  eprint       = {2609.15539},
  bibsource    = {dblp computer science bibliography, https://dblp.org}
}

@article{DBLP:journals/algorithmica/Zelikovsky97,
  author       = {Alexander Zelikovsky},
  title        = {A Series of Approximation Algorithms for the Acyclic Directed Steiner
                  Tree Problem},
  journal      = {Algorithmica},
  volume       = {18},
  number       = {1},
  pages        = {99--110},
  year         = {1997},
  url          = {https://doi.org/10.1007/BF02523690},
  doi          = {10.1007/BF02523690},
  bibsource    = {dblp computer science bibliography, https://dblp.org}
}

@article{DBLP:journals/corr/abs-1111-5473,
  author       = {Thomas Rothvo{\ss}},
  title        = {Directed Steiner Tree and the Lasserre Hierarchy},
  journal      = {CoRR},
  volume       = {abs/1111.5473},
  year         = {2011},
  url          = {https://doi.org/10.48550/arXiv.1111.5473},
  doi          = {10.48550/ARXIV.1111.5473},
  eprinttype   = {arXiv},
  eprint       = {1111.5473},
  bibsource    = {dblp computer science bibliography, https://dblp.org}
}

@article{lenstra1990approximation,
  title={Approximation algorithms for scheduling unrelated parallel machines},
  author={Lenstra, Jan Karel and Shmoys, David B and Tardos, {\'E}va},
  journal={Mathematical programming},
  volume={46},
  number={1},
  pages={259--271},
  year={1990},
  publisher={Springer}
}

@InProceedings{li_et_al:LIPIcs.ICALP.2024.106,
  author =	{Li, Shi and Xu, Chenyang and Zhang, Ruilong},
  title =	{{Polylogarithmic Approximations for Robust s-t Path}},
  booktitle =	{Proceedings of {ICALP}},
  pages =	{106:1--106:17},
  ISBN =	{978-3-95977-322-5},
  ISSN =	{1868-8969},
  year =	{2024},
  volume =	{297},
  URL =		{https://drops.dagstuhl.de/entities/document/10.4230/LIPIcs.ICALP.2024.106},
  URN =		{urn:nbn:de:0030-drops-202497},
  doi =		{10.4230/LIPIcs.ICALP.2024.106}
}

@article{rohwedder2026approximating,
  title={Approximating Submodular Orienteering via Rooted Subgraph Decomposition},
  author={Rohwedder, Lars},
  year={2026},
  journal      = {CoRR},
  volume       = {abs/2611.03212},
  eprinttype   = {arXiv}
}

@article{kamali2026approximating,
  title={Approximating Directed Telephone Multicast},
  author={Kamali, Shahin and Seyed-Javadi, Seyed-Mohammad},
  year={2026},
  journal      = {CoRR},
  volume       = {abs/2610.27422},
  eprinttype   = {arXiv}
}
\end{document}